# Measurement instruments for the cognitive mapping of physical concepts[*]

**Carlos Alberto dos Santos**
Department of Theoretical and Experimental Physics, Federal University of Rio Grande do Norte (UFRN), Natal, RN, Brazil
and
**Marco Antonio Moreira**
Institute of Physics, Federal University of Rio Grande do Sul (UFRGS), Porto Alegre, RS, Brazil

## Abstract

Concept-association tests are proposed as instruments that provide measures of proximity, or similarity, among physical concepts, through which a "cognitive map" of the conceptual organization that students assign to the concepts studied within a given topic may be obtained. The paper focuses primarily on describing two types of tests: numerical concept association and written concept association.

* This work was partially funded by FINEP.

† A preliminary and abridged version of this paper was presented at the Fourth National Symposium on Physics Education, Rio de Janeiro, January 8–12, 1979, as a communication entitled “Cognitive Mapping: MEASUREMENT INSTRUMENTS.”

## 1. INTRODUCTION

By Cognitive Mapping we mean the representation of the conceptual organization of a certain body of knowledge in people's minds.

Such conceptual organization, or Cognitive Structure, may, as a first approximation, be visualized through a simple geometric model in which concepts are represented by points in a spatial configuration.

The distances between the points in this configuration are proportional to the degrees of relationship among the concepts.

Thus, closely related concepts are represented by points that are very near one another, whereas concepts that are only weakly related are represented by points that are far apart.

Once the model has been defined, what remains is to develop and test measurement techniques for investigating it.

In science teaching in general, and in physics teaching in particular, problem solving has been widely used to investigate the acquisition of conceptual knowledge.

However, in research on cognitive structure, what one seeks is precisely information about that structure, not about the acquisition of concepts itself or about how those concepts are used in solving problems. What is to be investigated is the student's ability to relate, differentiate, and hierarchically organize a given set of concepts. How the student will use this structure to solve a problem is a different matter.

[*] English version of the article **“Instrumentos de Medida para o Mapeamento Cognitivo de Conceitos Físicos”**, de Carlos Alberto dos Santos e Marco Antonio Moreira, publicado na *Revista Brasileira de Física*, v. 9, n. 3, 835-848, 1979.

Problem solving involves not only the use of the acquired structure but also other abilities, such as reasoning, perseverance, flexibility, improvisation, and intuition. It therefore requires the control of a rather complicated set of variables, which may consequently be inefficient at the present stage of research in this area.

The instruments that seem suitable for investigating cognitive structure are the so-called word-association tests, which have yielded good results in the investigation of conceptual organization in memory [T58], [GH63], [BP70], [Sh72], [Sh73], [Pr76], and [RP76].

According to the literature, the numerical and written concept-association tests described below have been the most widely used; however, no comparative analysis of their applications in the field of science is known.

The Pairwise Association Test (TANC, in Portuguese), when applied in experiments on sensory perception, particularly auditory and visual perception, has yielded results in which the physical characteristics of the psychological stimuli (color and sound) were reproduced by statistical analysis [BP70], [IK60], and [IU60].

In this sense, it is reasonable to assume that if the organization of a set of concepts in people's minds follows a certain structure, that structure will be reflected in the measurements obtained with the TANC.

# 2. PAIRWISE ASSOCIATION TEST (TANC, in Portuguese)

## 2.1. Data Collection

All possible pairs of the concepts selected for the study are formed and presented in random order.

Each pair of concepts is followed by a scale from 1 to 7, with 1 representing the highest degree of relationship between the concepts in a pair, from the student's point of view, and 7 representing the lowest degree of relationship.

That is, when the two concepts in a pair are extremely closely related, the student should mark the number 1. Otherwise, the student should mark 7.

The numbers from 2 to 6 represent intermediate situations. The TANC has no time limit.

An example of this test, together with the instructions given to students, is provided in Appendix A.

## 2.2. Data Analysis

The TANC provides a direct measure of the degree of relationship between concepts, so the data can be entered directly into multidimensional scaling (MDS) programs [SM79a] and hierarchical cluster analysis (HCA) programs [SM79b].

MDS is a fitting technique capable of providing a spatial representation of a set of concepts on the basis of the similarity measures between them.

HCA, on the other hand, provides a representation of the concepts in terms of a hierarchy of clusters.

# 3. FREE WORD ASSOCIATION TEST (TAEC in Portuguese)

By applying the TAEC, an attempt is made to investigate the extent to which conceptual organization can be reflected through verbal association.

There are still some open questions concerning this test; therefore, this study is an attempt to contribute to a better understanding of this instrument.

## 3.1. Data Collection

Each of the concepts selected for the study (key concepts) is presented at the top of a sheet, and the subjects must write below it as many concepts (or words) as they can associate with the given concept within a specified time.

The task is generally performed for one minute for each key concept.

A sample TAEC sheet, together with the instructions given to students, is provided in Appendix B.

## 3.2. Data Analysis

The TAEC data are transformed into a similarity matrix whose elements are the coefficients of relationship between the concepts. This coefficient, defined by Garskof and Houston [GH63], ranges from 0 to 1.

Its validity is linked to the assumption that the degree of relationship, or similarity measure, between two concepts varies with the hierarchical order of the concepts or words associated with those concepts.

Both the number and the position of the concepts associated with a pair of key concepts are taken into account in defining the relationship coefficient.

Let us now define the relationship coefficient, or similarity measure $S_{uv}$, between concepts u and v.

Let u and v be two key concepts, and let A and B be the sequences of associated concepts:

$A = (u, a_2, …, a_j, …, a_m)$
$B = (v, b_2, …, b_i, …, b_n)$, with $n \geq m$.

To each element $a_j$ of A, in the j-th position, the value $(n - j + 1)^p$ is assigned, where n is the number of elements in B and p is a fixed positive number ($p \geq 0$).

In the same way, the value $(n - i + 1)^p$ is assigned to $b_i$ in the i-th position of B.

This means that the value assigned to the key concepts is p. The “psychological importance” of each associated concept is a function of its order of production. The weight p characterizes this property.

The greater the value of p, the greater the weight assigned to the first concepts associated.

The appropriate value of p depends on the characteristics of the key concepts. When they have dominant associated concepts, a high value of p is required.

In fact, this is still an open question, and, to date, no attempt to establish objective criteria for choosing the value of p is known.

In the present study, we used a criterion based on the goodness of fit of the configuration obtained through multidimensional scaling. That is, we considered p = 1, 2, and 3, and the value that provided the best fit was taken to be the most appropriate.

By assigning values to the positions of the concepts, we can construct the vectors:

$\mathbf{A} = \mathbf{B} = (n^p, (n - 1)^p, …, 1)$.

On the other hand, the intersection set, $C = (c_1, c_2, …, c_k)$, of sets A and B makes it possible to construct vectors $\bar{A}$ and $\bar{B}$ simply by replacing each element of C with the corresponding element of A and B, respectively.

$\bar{A} \cdot \bar{B}$ is a number that reflects the intersection of sets A and B. It can be shown [S78] that the maximum possible intersection is given by:

$\bar{A}^* \cdot \bar{B}^* = [n^p + (n - 1)^p]^2$.

The similarity measure $S_{uv}$ between concepts u and v is defined as the ratio of the intersection obtained, $\bar{A} \cdot \bar{B}$, to the maximum possible intersection, $\bar{A}^* \cdot \bar{B}^*$:

$$S_{uv} = (\bar{A} \cdot \bar{B}) / (\bar{A}^* \cdot \bar{B}^*), \quad 0 \leq S_{uv} \leq 1.$$

Thus, given a set of sequences of concepts associated with the key concepts, we can construct the similarity matrix S, whose elements are the $S_{uv}$ values.

Such a matrix can be analyzed by one of the multidimensional scaling algorithms or by hierarchical cluster analysis, in order to obtain the cognitive map of the group of students, as shown in other works by the authors [SM79a] and [SM79b].

# 4. OTHER TYPES OF TESTS

For information purposes, a brief description is included here of other types of tests that may also be used as measurement instruments for cognitive mapping [Po77].

## 4.1. Concept Tree

The student is given a list of concepts in alphabetical order and is asked to choose from that list the two concepts that are most closely related to each other. These two concepts must then be written in the middle of a blank sheet and joined by a line marked with the number 1. The student then has two options:

(a) Search among the remaining concepts on the list for the one most closely related to either of the two previously selected concepts, and connect it to that concept with a line marked with the number 2, and so on;

(b) If the list contains two concepts that are more closely related to each other than either is to any concept in the tree already begun with the first pair, a new tree may be started with this new pair.

The student then continues adding concepts to the tree or trees, following one of these rules or a third option:

(c) Connect trees when two concepts belonging to existing trees are more closely related to each other than either of them is to any of the remaining concepts on the list that already belong to a tree.

Each line connecting concepts or trees is numbered according to the order in which it was drawn. From these numbers, the “similarity” between each pair of concepts is determined, and a similarity matrix is constructed that can be analyzed by multidimensional scaling or hierarchical cluster analysis.

## 4.2. Concept Map

The student is given a set of gummed labels, each bearing a written concept. The student must then arrange the concepts on a sheet of paper, grouping together those that are most closely related. (The resulting spatial arrangement gives an idea of how the student sees the concepts in relation to one another.) After arriving at an arrangement considered satisfactory, the student must glue the labels onto the paper and draw lines connecting the concepts that he or she considers to be directly related.

The similarity between each pair of concepts can be obtained, for example, from the smallest number of lines connecting the concepts in the pair. A similarity matrix can thus be constructed and analyzed using the techniques already mentioned.

## 4.3. Concept Proposition

The objective of this test is to elicit propositions relating two or more concepts. There are several ways of administering this test. For example:

(a) Two concepts are given, and the student is asked to write a paragraph stating everything he or she knows about them.

(b) Two concepts are given, and the student must use them in a sentence that reflects the relationship between them.

(c) A sentence describing the relationship between two concepts is given, and the student must agree or disagree with it, providing a justification for the answer.

The sentences used in the justification are the propositions to be analyzed.

The propositions can be analyzed by converting the sentences into diagrams and the diagrams into digraphs [HNC65], from which a similarity matrix can be obtained.

# 5. CONCLUSION

This paper is concerned primarily with the description of two concept-association tests, TANC and TAEC, which have been used in research on cognitive structure at the Institute of Physics of UFRGS [M77], [S78], [SM79a], and [SM79b].

Results reported in the literature show that the TANC is a good instrument for accessing cognitive structure, particularly when applied in experiments on auditory and visual perception [BP70], [IK70], and [IU60].

On the other hand, the TAEC has been widely used in investigations of the cognitive structure of physics concepts [Sh72], [Sh73], [M77], and [Pr76]. However, the first attempt to compare the results of TANC and TAEC arose from Santos's work [S78], whose results suggest that the TAEC is influenced by a “semantic component.” That is, two concepts may be strongly associated simply because their names have similar meanings in everyday language.

All the tests described in this paper assume only that cognitive structure is made up of “conceptual nodes” interconnected by unspecified relationships (this assumption is certainly open to discussion, but that discussion is beyond the scope of this paper). They were proposed as measurement instruments for investigating this structure.

# REFERENCES

[BP70] Bricker, P. D., & Pruzansky, S. A comparison of sorting and pair-wise similarity judgment techniques for scaling auditory stimuli. Murray Hill, Bell Telephone Laboratories, 1970, pp. 1–9. Mimeographed.

[GH63] Garskof, B. E., & Houston, J. P. Measurement of verbal relatedness: an idiographic approach. Psychological Review, 70(3), 277–288, 1963.

[HNC65] Harary, F., Norman, R. Z., & Cartwright, D. Structural Models: An Introduction to the Theory of Directed Graphs. New York: John Wiley, 1965.

[IK60] Indow, T., & Kanazawa, K. Multidimensional mapping of Munsell colors varying in hue, chroma, and value. Journal of Experimental Psychology, 59(5), 330–336, 1960.

[IU60] Indow, T., & Uchizono, T. Multidimensional mapping of Munsell colors varying in hue and chroma. Journal of Experimental Psychology, 59(5), 321–329, 1960.

[M77] Moreira, M. A. An Ausubelian approach to physics instruction: an experiment in an introductory college course in electromagnetism. Ithaca: Cornell University, 1977. Doctoral dissertation.

[Po77] Posner, G. J. The Assessment of Cognitive Structure. Curriculum Series Research Report No. 5. Ithaca, New York: Cornell University, 1977.

[Pr76] Preece, P. F. W. Mapping cognitive structure; a comparison of methods. Journal of Educational Psychology, 68(1), 1–8, 1976.

[RP76] Rudnitsky, A. N., & Posner, G. J. The effect of content sequence on student learning. Ithaca: Cornell University, 1976. Paper presented at the 1976 Annual Meeting of the American Educational Research Association, San Francisco.

[Sh72] Shavelson, R. J. Some aspects of the correspondence between content structure and cognitive structure in physics instruction. Journal of Educational Psychology, 63(3), 225–234, 1972.

[Sh73] Shavelson, R. J. Learning from physics instruction. Journal of Research in Science Teaching, 10(2), 101–111, 1973.

[Sh74] Shavelson, R. J. Methods for examining representations of a subject-matter structure in a student's memory. Journal of Research in Science Teaching, 11(3), 231–249, 1974.

[SM79a] Santos, C. A., & Moreira, M. A. Cognitive Mapping: MULTIDIMENSIONAL ANALYSIS. Paper presented at the Fourth National Symposium on Physics Education, January 8–12, 1979, Rio de Janeiro.

[SM79b] Santos, C. A., & Moreira, M. A. Cognitive Mapping: HIERARCHICAL CLUSTER ANALYSIS. Paper presented at the Fourth National Symposium on Physics Education, January 8–12, 1979, Rio de Janeiro.

[S78] Santos, C. A. Application of Multidimensional Scaling and Hierarchical Cluster Analysis to the Cognitive Mapping of Physical Concepts. Porto Alegre: Institute of Physics, 1978. Master's dissertation.

[T58] Togerson, W. S. Theory and Methods of Scaling. New York: John Wiley, 1958, Chapter 11.

# APPENDIX A

## PAIRWISE CONCEPT ASSOCIATION TEST (TANC, in Portuguese)

### Instructions

This test is intended to determine how strongly you relate or associate certain physical concepts. The following page contains a number of pairs of concepts. Next to each pair there is a numerical scale ranging from 1 to 7. On this scale, 1 corresponds to a high degree of relationship between the concepts (e.g., electric charge and electric field, electric current and resistance), while 7 corresponds to practically no relationship (e.g., momentum and volume). If you think that the concepts in a given pair are closely related, place an X over the number 1 on the scale. On the other hand, if in your opinion one concept in the pair has nothing to do with the other, place an X over the number 7.

These are the two extreme situations; the numbers between 1 and 7 represent intermediate situations: the closer to 1 you place the X, the greater the relationship you perceive between the concepts, and the closer to 7, the weaker the relationship. (There is no time limit for this test.)

Example pairs listed on the original form (translated):

- Heat – Energy
- Work – Thermal equilibrium
- Energy – State variable
- State variable – Thermal equilibrium
- Heat – Work
- Temperature – Thermal equilibrium

- Temperature – Entropy
- Temperature – Heat
- Temperature – Specific heat
- Energy – Thermal equilibrium
- Entropy – State variable
- Entropy – Work
- Heat – Entropy
- Entropy – Energy
- Entropy – Specific heat
- Entropy – Thermal equilibrium
- Temperature – State variable
- Heat – State variable
- Work – State variable
- Specific heat – Thermal equilibrium
- Work – Specific heat
- Temperature – Energy
- Specific heat – State variable
- Work – Energy
- Heat – Specific heat
- Energy – Specific heat
- Heat – Thermal equilibrium
- Temperature – Work

# APPENDIX B

## FREE WORD ASSOCIATION TEST (TAEC, in Portuguese)

### Instructions

This test is intended to determine how many physical concepts you are able to associate with a given concept. We will give you a word (or words) representing a physical concept, and you should write next to it as many other words as possible. These words should belong to the field of physics, the everyday language of physics that you know from previous courses, this course, and the books you have studied or are currently studying. We do not expect you to be able to fill in all the spaces on a given page. We expect you to fill in as many as possible.

Below, we present an example:

ELECTRIC CHARGE

| | |
|---|---|
| Electric charge — electric field | Electric charge — electron |
| Electric charge — electric current | Electric charge — __________ |
| Electric charge — force | Electric charge — __________ |

On each of the following pages you will find a single physical concept. Proceed as in the example above, writing next to that concept as many words as you can associate with it within the field of physics. Be sure to think about the given concept and not about words you have already written. The given concept is repeated for this very reason.

You will have one minute for each page. The teacher or proctor will tell you when to turn the page. Do not turn to the next page before the teacher has given the signal.

Final response sheet (original page 14): TEMPERATURE, followed by fifteen blank lines, each beginning with the word “Temperature.”

**Translator’s note.** The original is a scanned copy. The translation preserves the article’s structure, terminology, citation keys, and mathematical notation as legible in the scan. The source’s printed pagination is 835–848. Minor typographical irregularities in the scan have not been silently used to alter the authors’ argument.